\documentclass[sigconf, nonacm]{acmart}

\usepackage[T5,T1]{fontenc}

\DeclareUnicodeCharacter{1ED3}{{\fontencoding{T5}\selectfont\`{\ocircumflex}}}
\DeclareUnicodeCharacter{01B0}{{\fontencoding{T5}\selectfont\uhorn}}
\DeclareUnicodeCharacter{01A1}{{\fontencoding{T5}\selectfont\ohorn}}

\usepackage{listings}
\usepackage{xcolor}
\usepackage{enumitem} 
\usepackage{xspace}
\usepackage{tikz}
\usepackage{algorithm}
\usepackage{algpseudocode}
\usetikzlibrary{positioning,calc,decorations.pathreplacing,shapes}
\usepackage{mathtools}
\mathtoolsset{showonlyrefs}
\usepackage[normalem]{ulem} 

\newcommand\vldbdoi{XX.XX/XXX.XX}

\newcommand\vldbavailabilityurl{}

\begin{document}
\title{Toward an Adaptive Optimizer for Generative Inference with Large Language Models}


\author{Ruben Mayer}
\affiliation{%
  \institution{University of Bayreuth, Germany}
}
\email{ruben.mayer@uni-bayreuth.de}

\author{Nikita Agrawal}
\affiliation{%
  \institution{University of Bayreuth, Germany}
}
\email{nikita.agrawal@uni-bayreuth.de}

\author{Alisa Pogodaeva}
\affiliation{%
  \institution{University of Bayreuth, Germany}
}
\email{alisa.pogodaeva@uni-bayreuth.de}

\begin{abstract}
LLM inference systems expose a growing set of optimizations for memory, compute, scheduling, and execution, making it increasingly difficult to hand-tune the systems for evolving generative workloads. We argue for introducing a logical--physical separation for generative execution. Our vision is to represent inference through logical state, operators, and constraints, and to map admissible logical plans to cost-optimized physical realizations. Because inference state and resource conditions evolve during generation, planning must be state-dependent and adaptive, with support for both physical and logical replanning. This abstraction aims to provide a common foundation for composing existing LLM serving optimizations and for building more autonomous and cost-aware inference systems.
\end{abstract}

\maketitle



\section{Introduction}

LLM inference has become a thriving research area in both machine learning~\cite{zhen-etal-2025-taming} and data systems~\cite{10.14778/3750601.3750703} with the goal to overcome memory and compute bottlenecks.
For example, techniques such as KV quantization and eviction reduce the size of the KV cache~\cite{agrawal2026benchmarkingkvcacheoptimizationstask} to mitigate memory bottlenecks. Sparse attention~\cite{nawrot-etal-2026-sparse} and speculative decoding~\cite{leviathan2023fast} increase decoding throughput by limiting the set of attended tokens and validating multiple draft tokens in parallel, tackling computational bottlenecks.

However, most optimizations do not come for free. Quantization and eviction of KV state reduce memory consumption but may affect accuracy~\cite{agrawal2026benchmarkingkvcacheoptimizationstask}. Sparse attention can accelerate decoding at the cost of potentially omitting relevant dependencies which can lead to lower accuracy~\cite{nawrot-etal-2026-sparse}. Speculative decoding preserves the target model's output distribution, so does not impact accuracy, but induces compute and memory overhead for the draft model.

As a result of this development and the involved trade-offs, selecting among the available inference mechanisms is becoming increasingly difficult. Which optimizations are admissible for a workload? Which combinations are compatible? How do they affect compute and memory resources, and how do they interact with co-located workloads?

This problem gets exacerbated with the advent of long-running agentic workloads that accumulate long contexts and feature a high number of turns between agents and LLMs. Such workloads can take a runtime in the order of minutes or hours to complete a task. As an example, AgencyBench~\cite{li-etal-2026-agencybench} covers scenarios that require an average of 90 tool calls, 1 million tokens, and hours of execution time to resolve. 
During this long runtime, both the state of the generative processes as well as environmental conditions (such as memory utilization in the compute infrastructure) may change, making a static configuration  inefficient. 

We argue that the question of how to optimally deploy and execute LLM inference workloads should be delegated to the inference system. Instead of requiring users or system administrators to choose execution mechanisms directly and maintaining them statically, the system should accept a high-level declarative specification of \emph{what} should be computed under which logical constraints and determine \emph{how} to execute it dynamically at runtime. 

Our proposal is complementary to recent work on LLM serving and AI systems (see Section~\ref{sec:related}). Existing declarative AI systems optimize semantic operators or coarse-grained generative workflows, while inference-serving systems select physical resources or runtime configurations, optimizing particular mechanisms such as batching and KV placement. We target a different layer and propose a common semantic and physical intermediate representation and dynamic optimization system for the evolving state \emph{within} generative requests.

In detail, our contributions are as follows.

\begin{itemize}

    \item \textbf{A compact logical model for generative execution.}
    We define logical state over token sequences, KV state, and model binding, a small
    set of operator families, and logical constraints that
    capture requirements such as attention semantics, generation semantics,
    and admissible KV state transformations.

    \item \textbf{A physical execution model.}
    We distinguish logical plans from physical plans and characterize
    physical implementations in terms of state representation, placement,
    and execution. 

    \item \textbf{A state-dependent cost model for physical planning.}
    We formulate the cost of a physical realization as a function of the
    logical state and runtime/resource state, enabling the planner to compare
    alternative realizations as sequence length, KV state, load, memory
    pressure, and other conditions evolve.

    \item \textbf{An adaptive replanning framework.}
    We introduce a replanning policy that can retain the current plan,
    trigger physical replanning when execution conditions change, or escalate
    to logical replanning when the current logical plan has no satisfactory
    physical realization. 

\end{itemize}

Together, these abstractions provide a common framework in which existing
serving techniques---including KV management, batching, disaggregation,
parallelism, speculative execution, and adaptive scheduling---can be
expressed and jointly optimized, while exposing open research questions
around cost estimation, plan enumeration, replanning frequency, and semantic
correctness.

\section{Generative Request Processing}

\begin{figure}[t]
\centering
\begin{tikzpicture}[font=\small,>=latex,node distance=5mm,
    main/.style={draw,align=center,minimum width=31mm,minimum height=7.5mm,inner sep=2.5pt},
    process/.style={main,rounded corners=2pt,fill=white},
    artifact/.style={main,fill=gray!8},
    side/.style={draw,rounded corners=2pt,align=center,minimum width=25mm,minimum height=8mm,inner sep=2.5pt,fill=white},
    arrow/.style={->,thick},
    feedback/.style={->,thick,dashed}
]

\node[artifact] (request) {
    User Request\\
    {\footnotesize prompt + constraints}
};

\node[process, below=of request] (logicalplanner) {
    Logical Planner (§\ref{sec:logical})
};

\node[artifact, below=of logicalplanner] (logicalplan) {
    Logical Execution Plans
};

\node[process, below=of logicalplan] (physicalplanner) {
    Physical Planner (§\ref{sec:physical})
};

\node[artifact, below=of physicalplanner] (physicalplan) {
    Physical Execution Plan
};

\node[process, below=of physicalplan] (executor) {
    Execution Engine
};

\node[artifact, below=of executor] (state) {
    Updated Execution State\\
    {\footnotesize log. state $\Lambda$ + phy. state $\Pi$ + sys. state $S$}
};

\node[process, below=of state] (replan) {
    Replanning Policy (§\ref{sec:policy})
};

\node[artifact, right=7mm of replan] (termination) {
    Termination
};

\node[side, right=7mm of physicalplanner] (cost) {
    Cost Model (§\ref{sec:cost})\\
    {\footnotesize $\hat C(P,\Lambda,\Pi,S)$}
};

\draw[arrow] (request) -- (logicalplanner);
\draw[arrow] (logicalplanner) -- (logicalplan);
\draw[arrow] (logicalplan) -- (physicalplanner);
\draw[arrow] (physicalplanner) -- (physicalplan);
\draw[arrow] (physicalplan) -- (executor);
\draw[arrow] (executor) -- (state);

\draw[arrow]
    (state.south east) --
    node[above right,font=\scriptsize] {termination}
    (termination.north west);

\draw[arrow]
    ([yshift=1.6mm]physicalplanner.east) --
    node[above,font=\scriptsize] {$P$}
    ([yshift=1.6mm]cost.west);

\draw[arrow]
    ([yshift=-1.6mm]cost.west) --
    node[below,font=\scriptsize] {$\hat C$}
    ([yshift=-1.6mm]physicalplanner.east);

\draw[arrow]
    (state.south) --
    node[right,font=\scriptsize] {$\Lambda, \Pi, S$}
    (replan.north);

\draw[arrow]
    (state.east) -| (cost.south);

\node[font=\scriptsize,anchor=west]
    at ([xshift=1mm,yshift=-4mm]cost.south) {$\Lambda,\Pi,S$};

\draw[feedback]
    ([yshift=1.5mm]replan.west) --
    ++(-7mm,0) |- (physicalplanner.west);

\node[font=\scriptsize,anchor=south,align=center]
    at ([xshift=-9mm,yshift=1mm]physicalplanner.west)
    { };

\draw[feedback]
    ([yshift=-1.5mm]replan.west) --
    ++(-14mm,0) |- (logicalplanner.west);

\node[font=\scriptsize,anchor=south,align=center]
    at ([xshift=-9mm,yshift=1mm]logicalplanner.west)
    {};

\node[below=5mm of replan,font=\scriptsize,align=center] (legend) {
    \tikz[baseline=-0.5ex]\draw[->,thick] (0,0) -- (5mm,0);
    \; normal flow
    \qquad
    \tikz[baseline=-0.5ex]\draw[->,thick,dashed] (0,0) -- (5mm,0);
    \; conditional replanning
};

\end{tikzpicture}
\vspace{-0.3cm}
\caption{
Optimization pipeline for generative processes.
}
\vspace{-0.2cm}
\label{fig:generative-request-processing}
\end{figure}
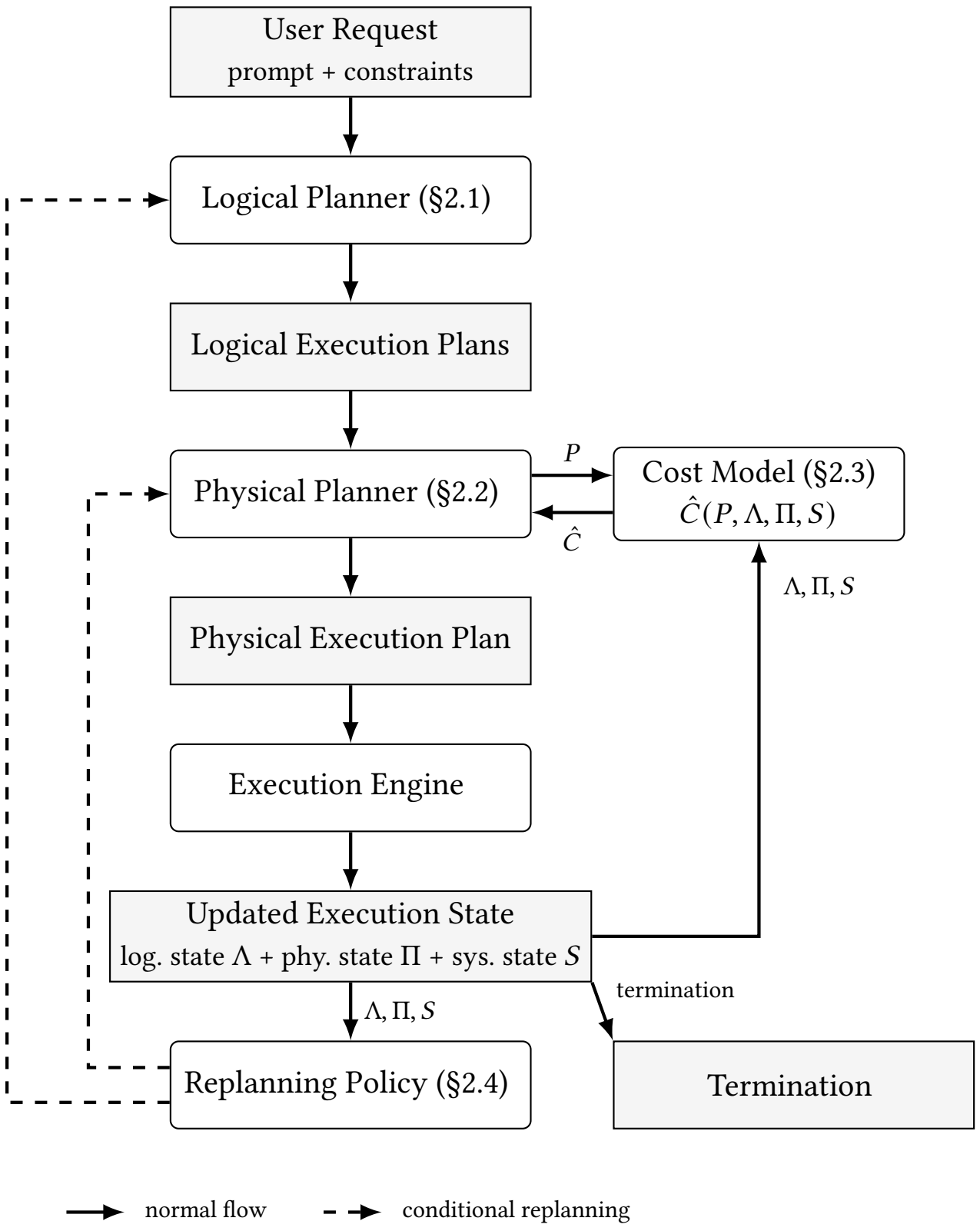

The core of our vision is to develop an optimization pipeline for generative processes (see Figure~\ref{fig:generative-request-processing}). Its core consists of a logical planner and a physical planner. A decision is logical if it changes the abstract inference state or transition semantics from which future tokens are generated, and physical if it changes only how the same abstract state and transition are represented or executed. The logical planner takes the initial state and constraints which are derived from the user request and constructs a set of admissible logical execution plans. This set is processed by a physical planner that performs cost-based optimization to generate a physical execution plan that is executed by the execution engine. During generation, execution state regarding both the logical progress of the generation as well as updated runtime state is monitored. Changing state can trigger physical or logical replanning cycles.

In its current form, the proposed model is tailored to decoder-only KV-cache transformers as a dominant LLM architecture. We discuss extensions to other generative architectures in Section~\ref{sec:challenges}.

\subsection{Logical Model}
\label{sec:logical}

\subsubsection{Logical State}

We define the core logical state in LLM inference as all objects that influence the sequence of generated tokens. For the decoder-only transformer architecture we consider, this state consists of just three basic components: (1) current token sequence, (2) KV state, and (3) model. Hence, the logical state $\Lambda(\gamma)$ of a given generative process $\gamma$ is a triple: $\Lambda(\gamma) = (\sigma, \kappa, \mu)$.

\textbf{Token Sequence.} Let the vocabulary of possible tokens be $T$. A token sequence is a finite ordered sequence
\[ \sigma = (\tau_1, \tau_2, \ldots, \tau_n),\quad \tau_i \in T. \]

It represents the tokens that logically constitute the context at a particular point in an inference computation. Please note that a token sequence is bound to a specific tokenizer that processes input text to create the tokens.

\textbf{Inference state.} The KV state associated with a token sequence $\sigma = (\tau_1, \tau_2, \ldots, \tau_n)$ is the collection of attention key/value representations that the model requires to evaluate subsequent tokens conditioned on that sequence and the bound model $\mu$. 

\textbf{Model.} The logical state includes a model binding ($\mu$) identifying the model and parameter version used by the generative process. 

Auxiliary logical state may include sampling state, stopping conditions, control position, and random state. While these may influence the sequence generation, they are not part of the logical model in terms of logical plan generation and optimization, but rather logical artifacts that are supplied to the logical sequence continuation.

\subsubsection{Families of Logical Operators}

Logical operators manipulate logical state. We introduce a compact set of operator families that distinguish themselves by what parts of logical state they affect. When creating logical plans, different instantiations are admissible for each logical operator family, depending on the state and logical constraints.

\paragraph{Model binding} \textsc{BindModel} selects a model and binds it to the execution context of the generative process:
\[\textsc{BindModel} : (\sigma,\kappa,\mu) \to (\sigma',\bot,\mu')\]

Binding a new model invalidates any previously computed KV state, as generally, KV states are model-specific. If the to-be-bound model $\mu'$ is not compatible with the tokenizer used to create $\sigma$ or uses a different chat template, re-tokenization or preprocessing of the current token sequence is necessary to create a token sequence $\sigma'$ that is compatible with~$\mu'$; checking tokenization compatibility and re-tokenization is part of $\textsc{BindModel}$.

\paragraph{Sequence transformation} \textsc{TransformSequence} ingests a token sequence $\sigma$ and transforms it into a different token sequence $\sigma'$:
\[\textsc{TransformSequence} : (\sigma, \kappa, \mu) \to (\sigma',\bot,\mu)\]

Examples include prompt optimization techniques such as rewriting~\cite{DBLP:conf/cidr/CetintemelCLRLC26, martins2026promptdatatypeindatabase}, pruning~\cite{li-etal-2023-compressing, jiang-etal-2023-llmlingua}, summarization and reordering. After a sequence has been transformed, any previously materialized KV state is invalidated.

\paragraph{State materialization.} \textsc{MaterializeState} ingests a token sequence $\sigma$ and computes the KV states that correspond to the input sequence under the bound model:
 \[\texttt{MaterializeState} : (\sigma, \kappa, \mu) \to (\sigma, \kappa', \mu).\]

For decoder-only KV transformers, this corresponds to computing the prefill.

\paragraph{State transformation} \textsc{TransformState}  transforms the KV state of a given sequence. It takes the current state $\kappa$ and produces a new KV state $\kappa'$ subject to the current sequence and bound model. The new state may differ from the original state on the \emph{logical} level:
\[\textsc{TransformState} : (\sigma, \kappa, \mu) \to (\sigma, \kappa', \mu).\]

The typical use case of state transformation is lossy KV cache compression. This comprises methods such as quantization, pruning, eviction, and merging of KV state~\cite{zhen-etal-2025-taming, agrawal2026benchmarkingkvcacheoptimizationstask}. The logical transformation implies that the subsequent generated token sequence may differ after applying \textsc{TransformState}~\cite{agrawal2026benchmarkingkvcacheoptimizationstask}. 

\paragraph{Token generation} \textsc{Decode} uses the bound model $\mu$ and the current KV state $\kappa$ to produce a new token $\tau$ that is appended to the current sequence $\sigma$ and a new set of $K$ and $V$ vectors that are appended to the KV state $\kappa$:
\[\textsc{Decode} : (\sigma, \kappa, \mu) \to (\sigma \mathbin\Vert \tau, \kappa \mathbin\Vert \{K,V\}, \mu).\]

\subsubsection{Logical Constraints}

To control on the logical level how output sequences are generated from input sequences, we introduce \emph{logical constraints}. Logical constraints specify properties that an execution must satisfy, without themselves being state or state-transforming operators.
Formally, we define a logical execution $E$ as a sequence of logical operator applications
\[E = \omega_{1}\circ \omega_{2}\circ \cdots \circ \omega_{n}\]

over logical states $(\sigma, \kappa, \mu)$.
A logical constraint $C$ is then a predicate over the execution and its intermediate states:
\[C(E)\in\{\text{true},\text{false}\}.\]

\paragraph{Categories of logical constraints}

\textbf{(1) Generation constraints} restrict the semantics of \textsc{Decode}. For example, they can impose deterministic generation or stochastic sampling with a specific temperature value. 
\textbf{(2) Attention constraints} restrict the state dependencies that a logical generation step may use. For example, they can impose that a generation step uses full attention or sparse attention on a given attention budget. This constraint may affect both \textsc{MaterializeState} and \textsc{Decode}. 
\textbf{(3) KV state constraints} restrict how the logical KV state may evolve. These constraints could, for example, prescribe using the full, uncompressed KV state, or allow for specific compression techniques such as quantization or eviction. KV state constraints affect all logical operators that manipulate KV state.
\textbf{(4) Sequence and model constraints} restrict how the current sequence $\sigma$ and model binding $\mu$ may change. Sequence constraints may prohibit rewriting, require designated spans to remain unchanged, or permit pruning and summarization only for selected parts of the context. These restrictions apply to the current sequence, including previously generated tokens. Model constraints may require a fixed model, admit a specified set of models, or restrict model switching to designated execution points. Together, these constraints affect \textsc{TransformSequence} and \textsc{BindModel} operators.

\paragraph{Sources of logical constraints} 
\textbf{(1) User-specified} constraints may regard the model, generation and attention semantics, or restrictions on KV state transformations. We stress that users are not forced to specify all possible constraints: they may specify certain constraints (e.g., regarding the model~\cite{10.1145/3725356}) and leave other aspects open for the runtime system to configure (e.g., regarding generation semantics).
\textbf{(2) System-imposed} constraints may exist due to supported execution semantics and hard-coded constraints. For example, hard constraints on the KV cache size may enforce sequence or state transformations when the sequence length crosses a threshold. If system-imposed constraints conflict with user-specified constraints, e.g. the user disallows any sequence and state transformation in this example, this may not admit any feasible execution. In such conflict cases, the decision is escalated to the user who would need to adapt their constraints to allow for a feasible plan.

\subsubsection{Logical Plans}
\label{sec:logical-plans}

\noindent\textbf{Operator families and bindings.}
The families of logical operators describe abstract transitions of the logical state $\Lambda=(\sigma,\kappa,\mu)$. A \emph{bound logical operator} $\omega=F[\theta]$ instantiates a family $F$ with a method and its semantics-affecting parameters $\theta$. For example, a state transformation binds a quantization method and its bit width, while a sequence transformation binds a pruning or rewriting procedure and its parameters. Adding a new compression technique extends the available bindings without introducing another abstract operation. The logical constraints determine which bindings are admissible.

\textbf{Composition and admissibility.}
A logical plan $L=(V_L,E_L)$ is a graph that composes bound logical operators, with edges specifying execution order and state flow. Plans may contain conditionals and repetition. A composition must satisfy operator preconditions and the constraints on the execution as a whole. For example, changing the sequence or model invalidates incompatible KV state, which must be materialized for the current sequence and model before decoding can continue.  
Different admissible logical plans may induce different token distributions.

\textbf{Logical candidate generation.}
The logical planner constructs a set of admissible logical plans from the current logical state $\Lambda_0$ and constraints $C$. Let $\mathcal{L}(C,\Lambda_0)$ denote the admissible logical continuations from state $\Lambda_0$. The planner produces an unranked candidate set $\mathcal{L}_{\mathrm{cand}}\subseteq\mathcal{L}(C,\Lambda_0)$. The physical planner subsequently searches for feasible physical realizations across this set, evaluates their costs under the runtime and resource state, and returns the best realization found together with its logical plan. It may select among the admitted semantic alternatives, but each implementation must preserve the semantics of its associated logical plan. 

To efficiently generate candidates, the logical planner uses a bounded catalog of \emph{continuation templates} applicable to the current state $\Lambda_0$. Within a search budget, it instantiates these templates with permitted operator bindings and propagates symbolic state information to check operator preconditions and discard infeasible extensions. Each complete bound candidate is checked against the execution-wide constraints $C$ before being added to $\mathcal{L}_{\mathrm{cand}}$. Templates can express different operator sequences such as materialization followed by decoding, or materialization followed by an initial decoding segment, state compression, and continued decoding.

\textbf{Rationale and scope.}
Returning multiple candidates defers commitment until implementation costs can be assessed. For example, a shorter context may reduce materialization and decoding work, whereas retaining the original context may enable reuse of an existing prefix materialization. The logical planner establishes the admissibility of both choices; their relative costs are determined during physical optimization.

\subsection{Physical Model}
\label{sec:physical}

The physical model maps the logical state and operators into a semantically faithful physical realization. 

\subsubsection{Physical State and Representation}

\paragraph{Physical State}
The physical state is the state that realizes the logical state at runtime of a generative process. If the logical state of a generative process $\gamma$ is $\Lambda(\gamma) = (\sigma, \kappa, \mu)$, then the corresponding physical state is denoted $\Pi(\gamma)$. It is a (semantically faithful) physical representation of the logical objects of $\gamma$.
$\Pi(\gamma)$ can change during the lifetime of $\gamma$. The key invariant is that $\Pi(\gamma)$ must always faithfully represent $\Lambda(\gamma)$, i.e., the physical state represents the logical state without changing its semantics.
In addition, physical state may contain auxiliary data that do not alter the logical semantics. For example, a speculative \textsc{Decode} operator may maintain draft-model weights, draft KV state, and uncommitted candidate tokens.

\paragraph{Physical Representation}
Logical objects can be physically realized along two dimensions.
\textbf{(1) Placement.} Where the data reside. Typically, inference systems are deployed in data centers that have a deep memory hierarchy, including GPU HBM (High-Bandwidth Memory), DRAM, Remote DRAM, and NVMe SSDs. Placement also concerns distribution and how the state is partitioned across devices.
\textbf{(2) Layout.} How the data are organized. Among the possible options are contiguous tensors, blocks/pages, or other specialized forms of data organization. Oftentimes, the layout is optimized based on the data type, access requirements, and placement.

\subsubsection{Physical Realization of Logical Operators}
\label{sec:physical-operators}

A logical operator specifies a state transition independently of how that transition is executed. The physical model associates each logical operator with one or more \emph{physical implementations} that realize its semantics over concrete representations and resources. The set of admissible implementations may depend on the physical representation of the input state, its placement, and the available hardware.

For example, a logical \textsc{MaterializeState} operation may be implemented using chunked execution~\cite{10.1145/3759441.3759444, 3691938.3691945}, different degrees of tensor or pipeline parallelism, different placements of the resulting KV state, and its physical realization may make use of prefix caching.  
Similarly, a logical \textsc{Decode} step may be realized by a single-request kernel, batched execution across several requests, or distributed execution over multiple devices.

\subsubsection{Physical Plans}

A \emph{physical plan} is an executable realization of a logical plan on a
particular serving system. We represent it as a directed execution graph $P = (V_P,E_P)$
whose vertices specify concrete execution mechanisms and whose edges describe their physical execution and data dependencies. A physical plan determines, for example, state layout and placement, kernel implementations, batching, parallelism, and communication.

A physical plan $P$ is a valid realization of logical plan $L$ if its execution preserves the semantics required by $L$. The specification in $L$ may permit implementation-dependent floating-point variation or require reproducible generation~\cite{10.1145/3830418.3843901}. The correspondence need not be one-to-one: one logical operator may be realized by several physical operations, while several logical operations may be fused, batched, or otherwise jointly executed physically. We denote by  $\mathcal{P}_{\mathrm{admissible}}(L)$ the set of all admissible physical plans for a given logical plan $L$. Note that not all admissible physical plans must be materialized in planning, but that a physical plan can only be considered for deployment if it is a member of  $\mathcal{P}_{\mathrm{admissible}}$.

\textbf{Physical plan enumeration.} Enumeration of physical plans, in principle, can be implemented in a manner similar to the logical plan enumeration discussed above. For each logical plan, the physical planner would determine all admissible alternatives and determine their estimated costs, maintaining the physical plan with the lowest estimate. In future work, we consider exploring Volcano/Cascades-inspired physical search with memoization and branch-and-bound pruning to reduce the planning costs~\cite{645478.757691, DBLP:journals/debu/Graefe95a}. These methods supply the relevant principles, but inference-specific subproblem boundaries and useful bounds remain research questions.

\subsection{Cost Model}
\label{sec:cost}

The cost of a physical plan $P$ is not a fixed function of the logical and physical state of a generative process, but also depends on the \emph{system state}. The system state $S$ includes all runtime state of the physical system that hosts the generative process. This includes system utilization parameters such as GPU and memory utilization, but also physical state and plans of concurrently served requests. These plans are relevant for costing multi-request optimizations such as prefix caching and continuous batching.

Let $\Lambda$ denote the current logical state, let $\Pi$ denote the current physical state, let $S$ denote the current system state, and let $P$ denote a candidate physical plan. 
The cost model predicts a vector of execution metrics:
\[
\widehat{\mathbf{c}}(P,\Lambda,\Pi,S)
  = (\widehat{T},\widehat{M},\widehat{B},\widehat{E}),
\]
where $\widehat{T}$ denotes predicted completion time, $\widehat{M}$ peak memory consumption, $\widehat{B}$ communication or data movement, and $\widehat{E}$ energy or monetary cost. An externally specified objective maps these metrics to a scalar planning cost:
\[
\widehat{C}(P,\Lambda,\Pi,S)
  = \phi\bigl(\widehat{\mathbf{c}}(P,\Lambda,\Pi,S)\bigr).
\]
Resource budgets can lead to an admissible plan becoming infeasible. For example, minimizing completion time under a memory budget $M_{\max}$ means setting $\widehat{C}=\widehat{T}$ and requiring $\widehat{M}\leq M_{\max}$. The cost function simply assigns an infinite cost to any infeasible plan. The objective and budgets are supplied externally, for example, through deployment policies or service-level agreements (SLAs).

\subsection{Replanning Policy}
\label{sec:policy}

Generative execution continuously changes both the logical state of a request and the surrounding runtime environment. A plan that was appropriate earlier may therefore become inefficient or infeasible later. We propose a replanning policy that decides whether execution should continue under the current plan or whether physical or logical replanning should be triggered.

At decision time $t$, let $\Lambda_t$ denote the logical state, $S_t$ the system state, $L_t$ the remaining continuation of the logical plan, $P_t$ its incumbent physical realization, and $\Pi_t$ the physical state of the generative process. The system evaluates $
    D_t =
    \mathrm{Replan}
    (\Lambda_{t}, \Pi_{t}, S_{t},L_t,P_t)$,
where
   $ D_t \in
    \{
        \mathrm{continue},
        \mathrm{physical},
        \mathrm{logical}
    \}$.
 Physical replanning handles ordinary changes in execution conditions, while logical replanning expands the search space when all possible physical realizations of the current logical plan are infeasible or inefficient. We propose a hierarchical policy: in the common case, execution simply continues, and physical or logical replanning is triggered only when state changes or expected benefits justify its overhead.

\paragraph{Initial physical planning.}
After logical planning, the physical planner receives an unranked set of admissible logical plans $\mathcal{L}_{\mathrm{cand}}$. The physical planner selects the cost-minimal feasible realization of all candidate plans according to the cost function:
\[
P^\star \in
\operatorname*{arg\,min}_{\substack{
L \in \mathcal{L}_{\mathrm{cand}}, 
P \in \mathcal{P}_{\mathrm{admissible}}(L)
}}
\hat{C}(P,\Lambda,\Pi,S).
\]

\paragraph{Physical replanning.}
In physical replanning, the physical planner selects among the admissible physical realizations of the remaining logical plan $L_t$:
\[
P^\star \in
\arg\min_{P \in \mathcal{P}_{\mathrm{admissible}}(L_t)}
\widehat{C}_{\mathrm{rem}}(P \mid \Lambda_t, \Pi_t, S_t).
\]
Here, $\widehat{C}_{\mathrm{rem}}$ evaluates transition and remaining execution jointly under the externally specified objective. It includes any required state conversion, migration, or recomputation, but excludes costs already incurred. Infeasible transitions or violations of resource constraints during transition or execution result in infinite cost. Continuing the incumbent realization is included whenever feasible. If no finite-cost realization is found, logical replanning is triggered.

\paragraph{Logical replanning.}
Logical replanning becomes necessary when the current logical plan admits no feasible physical continuation or when the best physical realization of the current logical plan violates a performance objective or has otherwise become inefficient. It generates new admissible continuations from the current state and execution history while preserving already committed output. Physical planning then searches across these candidates, accounting for transitions from $\Pi_t$ and the costs of remaining execution.
For example, memory pressure may make every admissible physical realization of the current logical plan infeasible, requiring a different logical step such as transforming the KV state.

\section{Case Study}
In our case study, we show the feasibility of the proposed system using two scenarios. Firstly, we present different logical and physical realizations of a given generative process, where the logical choice bounds the feasible physical plan space. Secondly, we present a scenario in which a physical decision, KV cache placement, yields vastly different costs that interact with the logical choice of KV precision. In both scenarios, we show that a simple cost model is  sufficient for optimal plan selection. We acknowledge that these scenarios do not take into account heterogeneous concurrent workloads and consider only a limited set of logical and physical operators. Despite these limitations, the case study serves as a preliminary indication of the feasibility of the described vision and provides evidence for the need for a logical-physical separation. We provide the code of both scenarios online~\cite{agrawal_adaptive_inference_optimizer}.

\paragraph{Scenario 1.} We serve Qwen3-30B-A3B-Instruct-2507-FP8~\cite{qwen3technicalreport} with vLLM~\cite{10.1145/3600006.3613165} on a single H100 (80\,GB) and use LongBench-v2~\cite{bai-etal-2025-longbench} prompts truncated to 32K, 64K, and 128K tokens, each decoding 256 tokens. We consider two logical plans that differ in the \textsc{TransformState} operator: an untransformed BF16 KV state (96\,KiB/token) and an FP8-quantized KV state (48\,KiB/token). Each logical plan is realized by 15 physical plans that vary the batch size ($B \in \{1,2,4,8,16\}$) and the prefill chunk size ($\{2\text{K},8\text{K},32\text{K}\}$ tokens), neither of which changes the logical plan. We measure LongBench-v2 accuracy per logical plan and throughput, time to first token (TTFT), time per output token (TPOT), and KV-cache occupancy per $(L,P)$ pair, with three repetitions. For cost prediction, we compare three models. The \emph{analytical} model derives throughput from first principles: prefill time from FLOPs and peak compute, decode time from the bytes of weights and KV state read per step and memory bandwidth, with the effective batch size capped by KV capacity. The \emph{learned} model is a gradient-boosted regressor trained directly on the measured throughput, using context length, batch size, chunk size, and KV bytes per token as features. The \emph{hybrid} model uses the same regressor to predict only the ratio between measured and analytical throughput, i.e., it learns the effects the analytical model misses, such as kernel efficiency. All three are trained on the 32K and 128K context lengths and evaluated on the held-out 64K.

\begin{figure}[t]
  \centering
  \includegraphics[width=0.9\columnwidth]{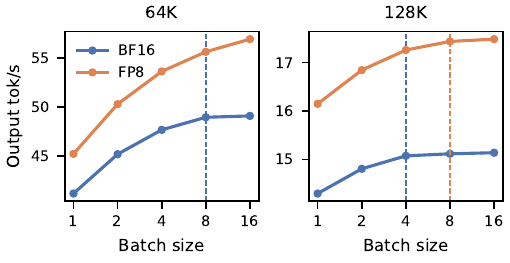}
  \vspace{-0.4cm}
  \caption{Output throughput vs.\ batch size for BF16 and FP8 KV at 64K and
  128K; dashed lines mark each plan's KV capacity, where BF16 throughput
  plateaus.}
  \vspace{-0.3cm}
  \label{fig:throughput}
\end{figure}

\emph{Results.} FP8 quantization changes accuracy by $-0.8$ to $-2.6$ points, within a $\pm$4.2-point 95\% confidence interval, while physical plans change it by at most 0.8 points (86--91\% identical answers; we attribute the remainder to non-deterministic batched kernels~\cite{10.1145/3830418.3843901}), which supports the logical--physical separation. The logical choice bounds the physical plan space: the engine admits 4 concurrent 128K requests under BF16 but 8 under FP8, exactly as predicted from the KV footprint, and BF16 throughput plateaus at this limit (Figure \ref{fig:throughput}). Across physical realizations of the same workload, throughput varies by up to 1.9$\times$; FP8 reaches 1.16$\times$ the peak throughput of BF16 at 64K and is 12.9\% faster even when the batch size is 1 at 128K. 

The best plan depends on constraints and objectives. To illustrate the impact of quality constraints on plan selection, we retrospectively admit logical plans with a measured accuracy loss of at most two percentage points relative to the BF16 baseline on the respective workload. This empirical criterion does not imply a prior quality guarantee for unseen requests. FP8 is faster at every context length, but under a 2-point accuracy tolerance,
it is admissible only at 64K and 128K (accuracy drops of 0.8 and 1.8 points), not at 32K (accuracy drop of 2.6 points); the best admissible plan is therefore BF16 at 32K and FP8 beyond, and the best static configuration loses 7.9\% throughput on average. On the unseen 64K context length workload, the hybrid cost model predicts throughput with a 19.2\% mean absolute percentage error (MAPE) and selects the best plan in all 5 load states, whereas the analytical estimate alone (7.3\% MAPE) selects a suboptimal plan in every state (9.9\% loss) and a purely learned model fails to interpolate (151\% MAPE), predicting 32K-level throughput for 64K requests.

\paragraph{Scenario 2.} The above plans differ in batching and chunking. To also vary KV state placement, we serve the same model in HF Transformers on one A100 (80\,GB): random prompts of 24K--128K tokens, $B \in \{1,\dots,4\}$, BF16 or INT8 KV state, and physical plans that keep 0--100\% of the layers' KV in pinned CPU memory, copied back asynchronously (prefetch) or synchronously. 

\emph{Results.} Placement changes both cost and admissibility: at 80K and $B{=}1$, offloading half of the BF16 KV raises TPOT by 4\% with prefetch but by 99\% without; INT8 is 17--21\% slower per token than BF16 on the GPU but 1.6$\times$ faster once all KV is offloaded; and GPU-resident BF16 is infeasible at 64K with $B{=}2$ and at 128K. Here, the empirical part of the hybrid cost model comes from per-layer microbenchmarks. The prediction of TPOT on unseen workloads is within 3--6\% MAPE, TTFT is within 3--4\%, and the best KV placement policy is predicted in all cases.

\section{Open Research Challenges}
\label{sec:challenges}

Realizing cost-based generative execution raises several open research questions beyond the abstractions introduced in this paper.

\emph{Plan-space design and enumeration.}
The optimizer must expose enough logical and physical alternatives to capture meaningful trade-offs without making the search space intractable. This includes deciding which serving techniques should appear as logical and physical choices and how combinations of several techniques can be efficiently enumerated. 

\emph{Cost estimation under dynamic state.} Our preliminary results indicate that analytical models or simple learned components may suffice in simple scenarios. It remains to investigate whether such models would break down in more complex scenarios, so that they may need to be replaced, at least in parts, by learned models~\cite{10.1145/3448016.3452838} or a learning-to-rank approach~\cite{10.14778/3583140.3583160}.

\emph{Adaptive replanning.}
Replanning too frequently may cost more than it saves, while replanning too rarely may leave the system with inefficient or infeasible plans. Open questions include when to trigger physical or logical replanning, how large a state change should justify optimization, and how to avoid instability when runtime conditions fluctuate.

\emph{Semantic correctness.}
Optimizations differ in whether they preserve the exact semantics of the model or alter the generated distribution. The system therefore needs precise rules for determining whether a physical realization satisfies a logical plan and whether a logical alternative remains admissible under the request's specification. This becomes particularly challenging for approximate techniques such as KV compression or sparse attention.

\emph{Multi-request and multi-tenant optimization.}
Plans cannot always be optimized independently. Batching, memory allocation, and scheduling decisions couple requests through shared resources. A broader challenge is therefore to extend per-request planning to workload-level optimization, where improving one request may increase the cost of others.

\emph{Interfaces to inference engines.}
The optimizer requires a sufficiently expressive interface to the underlying execution engine. Such an interface must expose physical choices and runtime statistics while remaining portable across evolving LLM serving systems. Defining this boundary is an important step toward making logical--physical optimization practical across different runtimes.

\emph{Generalization beyond KV-cache transformers.} Recurrent, state-space and hybrid architectures require an extension of the logical model to account for other forms of logical state. This concerns inference state, e.g., Mamba~\cite{gu2024mamba} state or recurrent states, as well as logical operator families.

\section{Related Work}
\label{sec:related}

\emph{Query Planning for Semantic  and AI Workloads.} Many systems are concerned with optimizing complex AI workflows using logical and physical query plans and cost-based optimizers. Examples include Compass~\cite{10.14778/3819518.3819524}, Abacus~\cite{10.14778/3796195.3796215}, Palimpzest~\cite{DBLP:conf/cidr/LiuRC0CCFK0SV25}, LOTUS~\cite{10.14778/3749646.3749685}, Sema~\cite{10.14778/3836663.3836685}, and Helium~\cite{10.1145/3802046}. The logical perspective of these works is coarse-grained as it treats LLM calls as operators. Our view extends their perspective by fine-grained modeling of logical operator graphs \emph{within} generative processes, allowing for the exploration of a variety of logical plans that preserve logical constraints.

\emph{LLM Serving.} In the physical layer, several related works propose mechanisms for optimized and adaptive LLM serving. OrbitFlow~\cite{10.14778/3796195.3796214} optimizes the KV cache layout dynamically at runtime, but does not account for logical (re)planning. vLLM~\cite{10.1145/3600006.3613165} introduced the paged attention abstraction to optimize KV cache memory management. SGLang~\cite{zheng2024sglang} optimizes KV cache reuse through RadixAttention. Physical planning can take these optimizations into account in planning and costing. Beyond that, we add the surrounding framework of logical planning which is not present in existing serving systems.

\emph{Classical query optimization.} Our design is influenced by methods such as cost-based optimization~\cite{10.1145/582095.582099}, dynamic replanning based on online statistics~\cite{10.1145/276305.276315, 10.1145/1007568.1007642}, or multi-objective query optimization~\cite{10.1145/2588555.2610527}. 
We reinterpret this topic in the context of generative processes and aim at designing a balanced optimization framework to account for logical semantic flexibility in LLM serving and physical cost-based optimization while keeping a separation of concerns between both.

\section{Conclusion}
\label{sec:conclusion}
We propose a two-layered optimization abstraction for generative processes, consisting of a logical and a physical planner. By introducing explicit logical state, logical constraints, physical realizations, cost-based planning, and adaptive replanning, the serving system can reason systematically about increasingly complex inference trade-offs. We hope this abstraction provides a foundation for composing existing optimizations and for developing more autonomous, portable, and cost-aware generative execution systems.


\bibliographystyle{ACM-Reference-Format}
\bibliography{sample}

\end{document}